\documentclass[conference]{IEEEtran}
\IEEEoverridecommandlockouts
\usepackage{amsmath,amsfonts}
\usepackage{algorithm}
\usepackage{array}
\usepackage[caption=false,font=normalsize,labelfont=sf,textfont=sf]{subfig}
\newcommand{\circled}[1]{\tikz[baseline=(char.base)]{
            \node[shape=circle,draw=black,fill=black, text=white,inner sep=0.5pt] (char) {#1};}}
\usepackage{textcomp}
\usepackage{stfloats}
\usepackage{url}
\usepackage{verbatim}
\usepackage{graphicx}
\usepackage{cite}
\usepackage{tcolorbox}
\usepackage{graphicx}
\usepackage{textcomp}
\usepackage{enumitem}
\usepackage{xcolor}
\usepackage{todonotes}
\usepackage{fontawesome}
\usepackage{makecell}
\usepackage{caption}
\usepackage{algorithm}
\usepackage{algpseudocode}
\algrenewcommand\alglinenumber[1]{\scriptsize #1:}
\usepackage[numbers,sort&compress]{natbib}
\def\BibTeX{{\rm B\kern-.05em{\sc i\kern-.025em b}\kern-.08em
    T\kern-.1667em\lower.7ex\hbox{E}\kern-.125emX}}
\newcounter{questioncounter}
\newcommand{\question}[2][]{
  \refstepcounter{questioncounter}
  \begin{tcolorbox}[
    colframe=gray,
    colback=white,
    boxrule=0.5pt,
    arc=3pt,
    left=0pt,
    right=0pt,
    top=0pt,
    bottom=0pt
  ]
  \ifx\\#1\\%
    \textbf{\faQuestionCircle\ Q\arabic{questioncounter}}: #2
  \else
    \hypertarget{#1}{}%
    \label{#1}%
    \textbf{\faQuestionCircle\ \hyperref[a:#1]{Q\ref*{#1}}}: #2
  \fi
  \end{tcolorbox}
}
\begin{document}

\title{Runtime Programmable Thermal Management for Co-Packaged Optics Using DVFS\\

}


\author{
\IEEEauthorblockN{
Dewan Saiham\textsuperscript{1},
Tasnuva Farheen\textsuperscript{2}, and
Sazadur Rahman\textsuperscript{1}
}
\IEEEauthorblockA{
\textit{\textsuperscript{1}CREOL, The College of Optics and Photonics,
University of Central Florida}\\
\textit{\textsuperscript{2}Department of CSE, Louisiana State University}\\
\textsuperscript{1}\{dewan.saiham, mohammad.rahman\}@ucf.edu,
\textsuperscript{2}tfarheen@lsu.edu
}
\vspace{-0.3in}
}

\maketitle

\begingroup
\renewcommand{\thefootnote}{*}
\footnotetext{This is the author's version of the paper to be presented at the 2027 IEEE/ACM Design, Automation and Test in Europe Conference (DATE).}
\endgroup

\begin{abstract}
The integration of photonic interconnects in silicon-photonic (SiPh) interposers for co-packaged optics (CPO) systems offers significant advantages in bandwidth, energy efficiency, and scalability for emerging data-intensive applications such as artificial intelligence (AI), high-performance computing, and quantum photonics. However, the close proximity of photonic devices to high-performance electronic circuits introduces severe thermal challenges, as operating condition-dependent power dissipation leads to localized hotspots and dynamic temperature variations. These fluctuations affect photonic interconnects through the temperature-dependent resonance behavior of micro-ring resonators and other optical devices, degrading signal integrity and increasing bit error rate (BER). Existing thermal management approaches rely on heat spreaders, heat sinks, and package-level optimizations based on thermal sensitivity models but typically assume static power dissipation, making them ineffective under dynamic runtime conditions. We show that heat maps derived from static power simulations are insufficient to capture and mitigate thermal drift in photonic integrated circuits. To address this, we present, for the first time, an operating condition-aware electro-photonic co-simulation framework that captures runtime activity, power dissipation, thermal behavior, and photonic performance in a unified flow. We further propose a dynamic voltage and frequency scaling (DVFS)-based control mechanism that adaptively regulates operating conditions based on real-time switching activity. Evaluated on AES, Raven SoC, and NVDLA designs, results show that increasing workload elevates temperature and degrades BER, while DVFS reduces temperature and improves BER by multiple orders of magnitude, reaching up to $\sim$21 orders. This establishes operating condition-aware DVFS as an effective solution for reliable photonic communication in future CPO systems.

\end{abstract}


\section{Introduction}\label{sec:intro}
\IEEEPARstart{F}{or} decades, computing performance advanced largely through transistor scaling following Moore’s law. However, device scaling alone is no longer sufficient to sustain system-level growth. Data movement has become a major bottleneck as modern servers, accelerators, and AI systems demand rapidly increasing I/O bandwidth~\cite{minkenberg2021co, mahajan2021co}. Meanwhile, electrical interconnects face limitations in energy efficiency, area scaling, and signal integrity due to copper loss, package pin density, and serializer/deserializer complexity~\cite{minkenberg2021co, gholami2024ai, mahajan2021co}. Consequently, system design is shifting toward bandwidth-centric architectures that enable efficient data movement under power, area, and thermal constraints~\cite{minkenberg2021co, mahajan2021co, yang2025heterogeneous}. This challenge is especially critical for AI and large-scale computing, where growing workloads demand unprecedented bandwidth and energy efficiency~\cite{yang2025heterogeneous,sevilla2022compute}.

\begin{figure}[!t]
\centering
\includegraphics[width=1.0\linewidth]{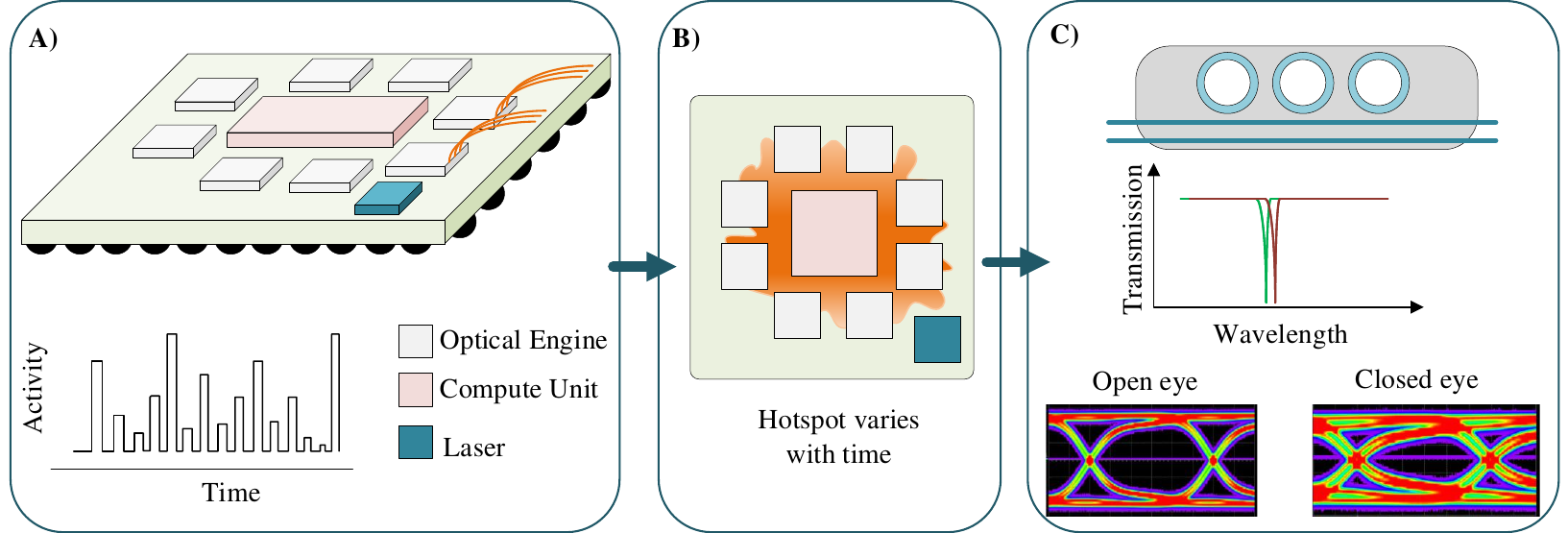}
\caption{\small Effect of dynamic operating conditions on photonic-link reliability. (a) Time-varying activity causes nonuniform power. (b) Transient hotspots affect nearby photonic devices. (c) Thermal resonance shifts cause eye closure and signal degradation..}
\label{fig:temp_effects}
\end{figure}

To address these challenges, heterogeneous integration and chiplet-based design combine logic, memory, and I/O chiplets within a single package using silicon interposers, redistribution layers, through-silicon vias, and 2.5D/3D integration~\cite{zhou2019silicon,wang2021overview,liang2021recent,zhang2023high}. These architectures improve integration density, communication efficiency, and flexibility~\cite{lee2010three,minkenberg2021co}. Co-packaged optics (CPO) further shortens electrical paths by placing photonic components close to electronic compute devices, reducing channel loss while improving bandwidth density and energy efficiency~\cite{tan2023co,du2023detachable,minkenberg2021co,xiang2021perspective}. Compared with pluggable optics (15--20~pJ/bit), CPO can reduce energy consumption to approximately 5--10~pJ/bit~\cite{broadcom_th5_bailly_cpo_2023}. Silicon-photonic (SiPh) interposers enable high-bandwidth, low-latency communication among chiplets within a common package~\cite{taheri2022resipi,karempudi2024analysis, saiham2026optolink, saiham2025can}. These advantages have driven strong industry interest~\cite{yang2025heterogeneous}, with tightly integrated electro-photonic systems also emerging in areas such as quantum photonics~\cite{lee2010three,liang2021recent}.

Despite these advantages, tightly integrating electronic and photonic components in CPO introduces significant thermal reliability challenges. Electronic circuits generate spatially nonuniform, operating condition-dependent heat, with switching activity, supply voltage, and frequency directly affecting power dissipation~\cite{fornaciari1998power,hung2004total}. In contrast, temperature-sensitive photonic devices such as lasers and microring resonators (MRRs) can experience wavelength shifts and signal degradation under small thermal variations~\cite{bogaerts2012silicon,sutton2008laser}. Existing CPO thermal-management approaches, including heat sinks, spreaders, and package-level optimization, are typically evaluated under \textbf{steady-state conditions}~\cite{tian2024progress,tan2023co}. However, practical systems exhibit time-varying power and transient hotspots~\cite{kumar2018system,sevilla2022compute}. As shown in Fig.~\ref{fig:temp_effects}, these variations can thermally perturb nearby photonic components, causing resonance shifts, eye closure, and degraded link reliability. This motivates operating condition-aware, transient thermal modeling for SiPh interposer-based CPO systems.

The central research questions addressed in this work are:

\question{How do dynamic power variations affect photonic components, and are static thermal-resilient PIC design strategies sufficient under runtime conditions?}

\question{How can the temperature sensitivity of photonic components be accurately modeled under dynamically varying operating conditions in CPO systems?}

\question{How can reliable operation of temperature-sensitive photonic components be maintained under operating condition-induced thermal variations?}

To address these questions, this paper makes the following contributions:

\begin{itemize}[leftmargin=*]

\item We develop a unified electro-photonic co-simulation framework linking operating conditions, power dissipation, thermal behavior, and photonic interconnect performance in CPO systems.

\item We extract post-layout power profiles and generate spatial thermal maps, showing that peak temperature and hotspot locations vary with voltage and frequency, highlighting the limitations of static thermal assumptions.

\item We quantify thermal degradation of photonic interconnects, where peak temperatures reach 345--362~K and BER increases to $10^{-3}$--$10^{-2}$, about 9--11 orders above the $10^{-12}$ reliability target.

\item We propose an operating condition-aware DVFS approach that reduces peak temperature by up to $\sim$30--40~K, restores eye opening, and improves BER by multiple orders of magnitude across AES, Raven, and NVDLA.

\end{itemize}

\noindent To the best of our knowledge, this is the first work to incorporate operating condition-dependent dynamic power into thermal modeling of SiPh interposer-based CPO systems for realistic electro-thermal-photonic analysis. The paper is organized as follows: Sec.~\ref{sec:background} covers background, Sec.~\ref{sec:workflow} methodology, Sec.~\ref{sec:dvfs} DVFS control, Sec.~\ref{sec:setup} simulation setup, Sec.~\ref{sec:results} results, and Sec.~\ref{sec:conclusion} conclusions.

\section{Background and Motivation}\label{sec:background}

This section introduces CPO, photonic interconnects, the thermal sensitivity of photonic components, and the motivation for operating condition-aware thermal management.

\vspace{-0.1in}

\subsection{Co-packaged Optics (CPO)}


\begin{figure}[!t]
\centering
\includegraphics[width=1.05\linewidth]{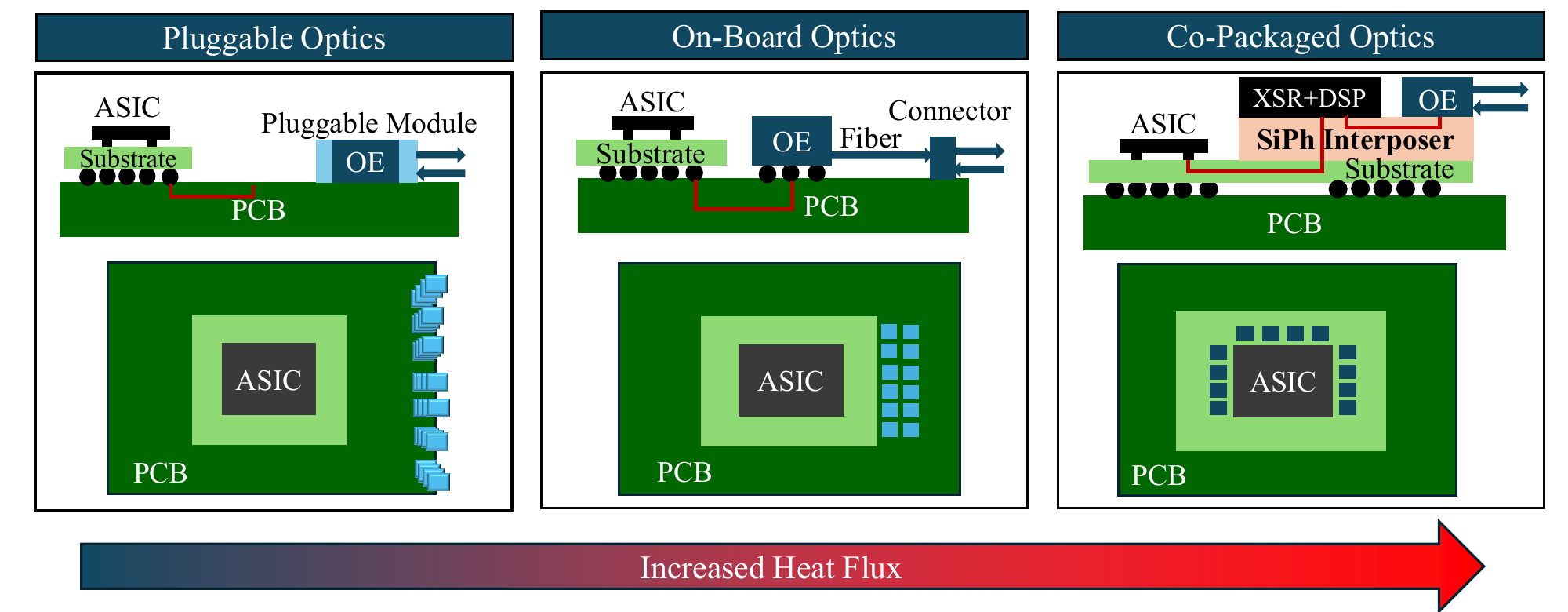}
\caption{\small Evolution from pluggable optics to CPO, where shorter electrical paths improve efficiency but increase localized heat flux.}
\label{fig:cpo_evolution}
\end{figure}

CPO integrates the optical engine within the same package as the host electronic chip, typically using a shared substrate or interposer~\cite{minkenberg2021co,lau2025co}. By placing the optical interface closer to the ASIC, CPO shortens electrical paths and supports side-by-side, 2.5D interposer-based, or 3D heterogeneous integration~\cite{chen2025electronic,tian2024progress}. As shown in Fig.~\ref{fig:cpo_evolution}, the transition from pluggable optics to on-board optics and CPO brings the optical engine progressively closer to the compute die, improving bandwidth and energy efficiency while increasing localized heat flux~\cite{lau2025co,mahajan2021co,yang2025heterogeneous}. SiPh interposers further provide electrical and photonic connectivity through integrated waveguides, modulators, and detectors, enabling high-bandwidth, low-loss communication beyond conventional electrical-link limitations~\cite{lee2022beyond}.

\subsection{Photonic Interconnect}\label{subsec:photonic_interconnect}


\begin{figure}[b]
\centering
\includegraphics[width=0.4\textwidth]{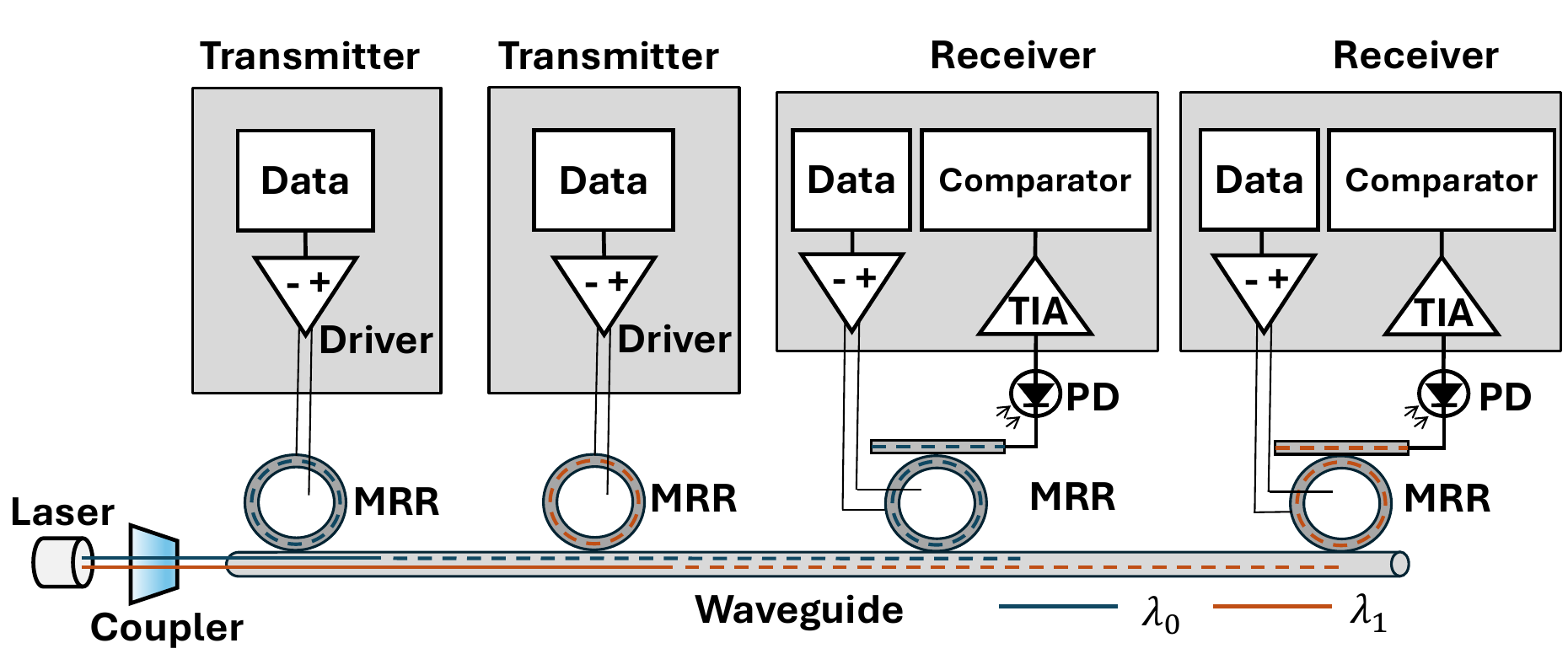}
\caption{\small Photonic interconnect on a SiPh interposer showing optical generation, MRR modulation, waveguide transmission, and PD/TIA-based reception.}
\label{fig:interconnect}
\end{figure}

As electrical interconnects face limitations in bandwidth density, signal integrity, and power efficiency, photonic links offer an attractive alternative for short-reach, high-throughput CPO communication. A typical link, shown in Fig.~\ref{fig:interconnect}, includes a laser, couplers, waveguides, modulators, filters, photodetectors (PDs), and interface electronics. Laser light is coupled into on-chip waveguides~\cite{marchetti2019coupling}, while microring resonators (MRRs) provide modulation and wavelength-selective filtering~\cite{bogaerts2012silicon}. Integrated heaters tune MRR resonances against process and temperature variations~\cite{miller2009device}. At the receiver, PDs and transimpedance amplifiers convert the optical signal back to the electrical domain. Wavelength-division multiplexing further increases bandwidth by carrying multiple wavelengths on a single waveguide~\cite{werner2017designing,morris2012dynamic}. Although photonic interconnects provide high bandwidth density, low loss, and improved energy efficiency, the temperature sensitivity of resonant devices necessitates thermal-aware CPO design.

\subsection{Thermal Impact on Photonics}


As discussed previously, photonic interconnects rely on waveguides, MRRs, and interferometric structures for high-speed data transmission. In CPO systems, their proximity to high-power electronics makes them highly temperature-sensitive. \circled{\small 1} This sensitivity is largely driven by the thermo-optic (TO) effect, where the refractive index varies with temperature \((dn/dT)\). In MRRs, this changes the effective optical path length and shifts the resonance wavelength~\cite{bogaerts2012silicon}, with reported shifts on the order of tens of picometers to approximately 0.1--0.14~nm/°C~\cite{yamagata2004wide}. \circled{\small 2} MZMs similarly experience temperature-dependent phase shifts that alter their transmission response~\cite{guha2010minimizing}.

\subsection{Limitations of Existing Work and Motivation}\label{subsec:motivation}

Various thermal management techniques have been explored for CPO systems, including heat sinks, TIMs, forced-air cooling, and liquid cooling. Conventional methods improve heat removal through conduction and convection, while liquid cooling offers more uniform cooling for high-power systems~\cite{mahajan2021co}. Advanced approaches such as microchannel, two-phase, and thermoelectric cooling have also been proposed~\cite{tan2023co}, with TIMs enhancing thermal conduction~\cite{chang2023novel}. However, key limitations remain. \circled{\small 1} These approaches are largely static and do not adapt to dynamic operating conditions that can create transient hotspots and nonuniform thermal profiles. \circled{\small 2} Moreover, while electronic thermal management is well studied, operating condition-induced effects on photonic devices remain less explored. In contrast, DVFS can dynamically reduce power and thermal stress by scaling voltage and frequency~\cite{suleiman2005dynamic, le2010dynamic}. Motivated by this gap, we investigate the research questions in Sec.~\ref{sec:intro} and propose a DVFS-based solution in Sec.~\ref{sec:workflow}.

\section{Operating Condition-Aware Thermal–Photonic Co-Simulation Framework}\label{sec:workflow}

This section presents the operating condition-dependent thermal model and electro-photonic co-simulation framework used to evaluate the impact of dynamic operating conditions on photonic interconnect reliability.
\vspace{-0.1in}

\subsection{Research Gap: Runtime Thermal Dependency}\label{subsec:math_model}

To capture the interaction between operating condition-dependent power dissipation and thermal behavior, we model the digital module using a lumped thermal RC framework, enabling transient and steady-state temperature analysis.

The thermal behavior is described by~\cite{skadron2008thermal_tutorial}:
\begin{equation}
P(t) = C_{\text{th}} \frac{dT(t)}{dt} + \frac{T(t)}{R_{\text{th}}}
\label{eq:thermal_main}
\end{equation}
where \(P(t)\) is the time-dependent circuit power, \(C_{\text{th}}\) and \(R_{\text{th}}\) are the thermal capacitance and resistance, and \(T=T_{\text{hot}}-T_{\text{amb}}\) is the temperature rise above ambient. The term \(C_{\text{th}}\frac{dT}{dt}\) captures transient heat storage, while \(\frac{T}{R_{\text{th}}}\) represents heat dissipation through the package and cooling path.

Rearranging Eq.~\ref{eq:thermal_main} gives:
\begin{equation}
\frac{dT}{dt} + \frac{1}{R_{\text{th}} C_{\text{th}}} T = \frac{P(t)}{C_{\text{th}}}
\label{eq:thermal_transient}
\end{equation}
with thermal time constant \(\tau=R_{\text{th}}C_{\text{th}}\), which determines the response rate to power changes.

At steady state, \(\frac{dT}{dt}=0\), yielding:
\begin{equation}
P = \frac{T}{R_{\text{th}}}
\label{eq:thermal_steady}
\end{equation}
showing that the steady-state temperature rise is proportional to input power and thermal resistance.

The circuit power consists of static and dynamic components:
\begin{equation}
P_{\text{total}} = P_{\text{static}} + P_{\text{dynamic}}
\label{eq:total_power}
\end{equation}

For active digital circuits, switching power is given by~\cite{hung2004total}:
\begin{equation}
P_{\text{dynamic}} = \alpha C V^2 f
\label{eq:dynamic_power}
\end{equation}
where \(\alpha\) is the switching activity, \(C\) is the effective capacitance, \(V\) is the supply voltage, and \(f\) is the operating frequency. Thus, dynamic power varies quadratically with \(V\) and linearly with \(f\), making voltage and frequency key controllable operating parameters. Changes in these parameters alter power dissipation and, through Eq.~\ref{eq:thermal_transient}, the transient temperature and hotspot behavior. \textbf{This directly couples runtime operating conditions to thermal response, which is critical in CPO systems where small temperature variations can significantly affect photonic-device performance.}

\vspace{-0.1in}

\subsection{Overall Flow}\label{subsec:flow}

\begin{figure}[!t]
\centering
\includegraphics[width=0.4\textwidth]{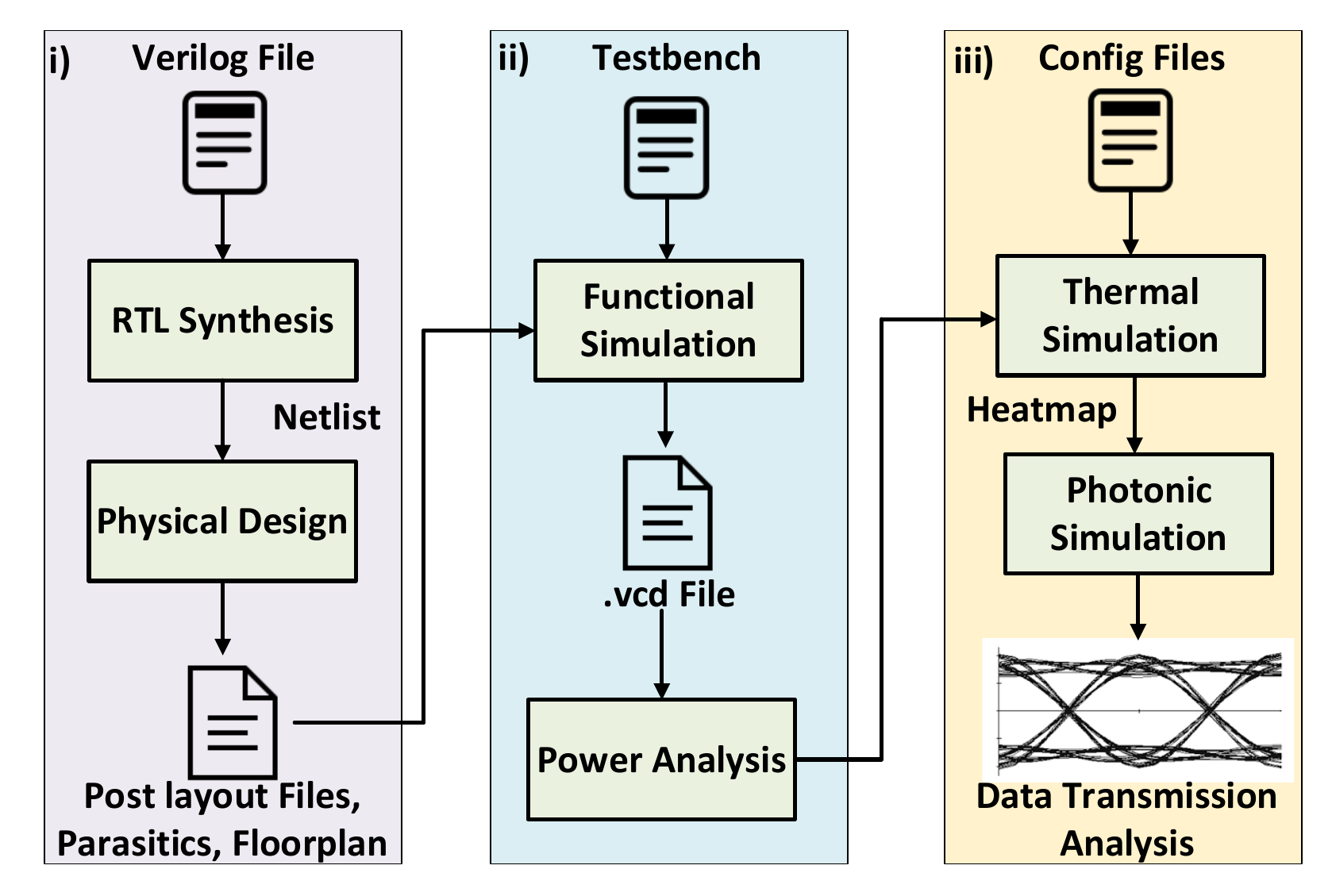}
\caption{\small Overview of the electro-photonic co-simulation framework integrating RTL-to-layout flow, activity-based power analysis, thermal heatmap generation, and temperature-aware photonic simulation.}
\label{fig:sim_method}
\end{figure}

Since no off-the-shelf CAD tool supports unified electro-thermal-photonic co-simulation for CPO systems, we develop a custom multi-stage framework integrating industry-standard EDA, thermal, and photonic tools, as shown in Fig.~\ref{fig:sim_method}. Based on the dependency established in Sec.~\ref{subsec:math_model}, the framework propagates operating conditions through power and thermal models to evaluate their impact on photonic performance. In-house conversion scripts enable consistent data transfer across simulation domains. The framework consists of three stages:

\begin{enumerate}[leftmargin=*]

\item \textbf{Physical Design and Parasitic Extraction:}
\begin{itemize}[leftmargin=*]
\item RTL modules are described in Verilog and synthesized using standard-cell libraries to generate a gate-level netlist.
\item The netlist undergoes place-and-route (P\&R) to obtain the physical implementation.
\item Post-layout data, including floorplan, extracted RC parasitics, and design files (.v, .ddc, .sdc), are generated for accurate layout-aware analysis.
\end{itemize}

\item \textbf{Functional Simulation and Power Profiling:}
\begin{itemize}[leftmargin=*]
\item The post-layout netlist is simulated under different operating conditions using testbenches.
\item Value change dump (.vcd) files capture time-resolved switching activity.
\item Switching activity and extracted parasitics are used to estimate dynamic, short-circuit, and leakage power.
\end{itemize}

\item \textbf{Electro-Thermal and Photonic Co-Simulation:}
\begin{itemize}[leftmargin=*]
\item The operating condition-dependent power profile \(P(t)\), floorplan, and thermal parameters are provided to the thermal solver.
\item The solver computes the spatio-temporal temperature distribution and generates chip-level heatmaps.
\item Thermal profiles are mapped onto photonic structures such as waveguides and MRRs.
\item Temperature-dependent refractive-index and resonance shifts are evaluated to quantify their impact on signal integrity and data transmission.
\end{itemize}

\end{enumerate}

By capturing the operating condition--power--temperature coupling, the proposed framework enables realistic evaluation of photonic-interconnect reliability under dynamic conditions.

\subsection{Physical Layout and Thermal Coupling Model}

\begin{figure}[!t]
\centering
\includegraphics[width=0.25\textwidth]{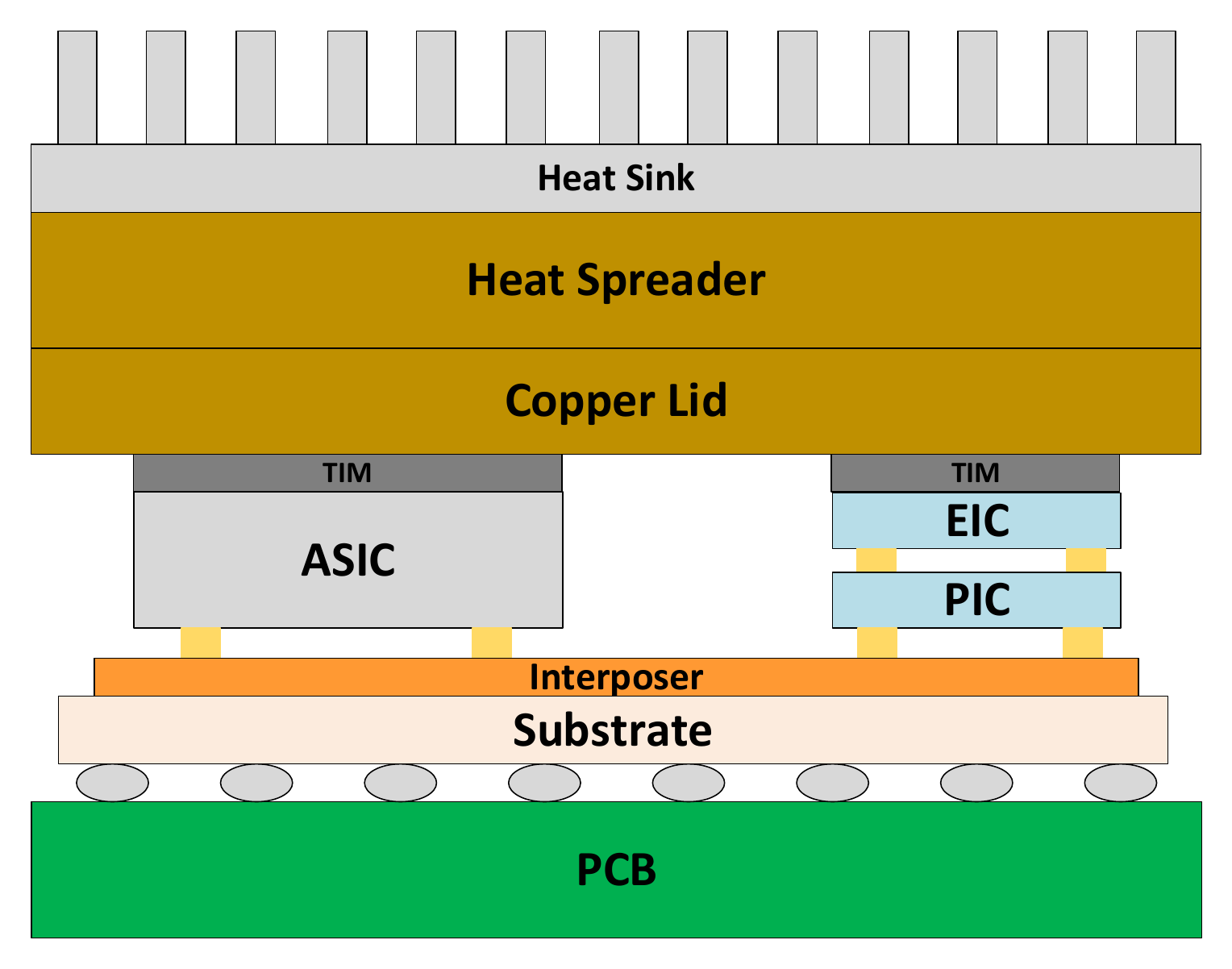}
\caption{\small CPO integration and thermal stack showing shared electronic-photonic integration and package-level heat removal.}
\label{fig:cpo_intersection}
\end{figure}

In the proposed framework, electronic and photonic regions share a common coordinate system to capture spatial thermal coupling within the CPO package. As shown in Fig.~\ref{fig:cpo_intersection}, both are integrated on a common interposer/substrate, while heat spreads laterally through silicon and vertically through the active layer, thermal interface material (TIM), copper heat spreader, and cooling structure. Thermal behavior is modeled using HotSpot's grid-based 3D thermal RC network. Post-layout floorplan and spatial power data are mapped onto the active silicon layer, generating temperature maps that preserve the proximity between electronic hotspots and nearby photonic devices. Using the shared coordinates, the local MRR temperature is transferred to Lumerical INTERCONNECT to evaluate resonance detuning, eye opening, and BER. Other optical components are kept at nominal conditions to isolate MRR thermal effects, though their temperature dependence can be included similarly.

\section{DVFS-Based Control Framework}\label{sec:dvfs}

This section introduces dynamic voltage and frequency scaling and presents the proposed operating condition-aware DVFS control architecture for adaptive thermal management.


\subsection{Dynamic Voltage and Frequency Scaling}

DVFS is widely used to improve digital-system energy efficiency by dynamically adjusting supply voltage and operating frequency. \circled{\small 1} Unlike fixed operating points, DVFS enables runtime adaptation to balance performance and power. The concept was introduced by Weiser \textit{et al.}~\cite{weiser1994scheduling}, and similar principles are used in modern systems such as the Linux \textit{ondemand} governor. \circled{\small 2} As shown in Eq.~\ref{eq:dynamic_power}, dynamic power scales quadratically with voltage and linearly with frequency; therefore, reducing these parameters can substantially lower power consumption with limited performance impact~\cite{rountree2009adagio, ge2007cpu, hsu2005towards}. Modern processors also support fine-grained DVFS across cores and subsystems~\cite{dorsey2007integrated}. \circled{\small 3} In CPO systems, DVFS can reduce heat generation at the source, suppress thermal hotspots, and protect temperature-sensitive photonic components, complementing conventional package-level cooling.


\subsection{Operating Condition-Aware DVFS Control Architecture}

\begin{figure}[!t]
\centering
\includegraphics[width=0.45\textwidth]{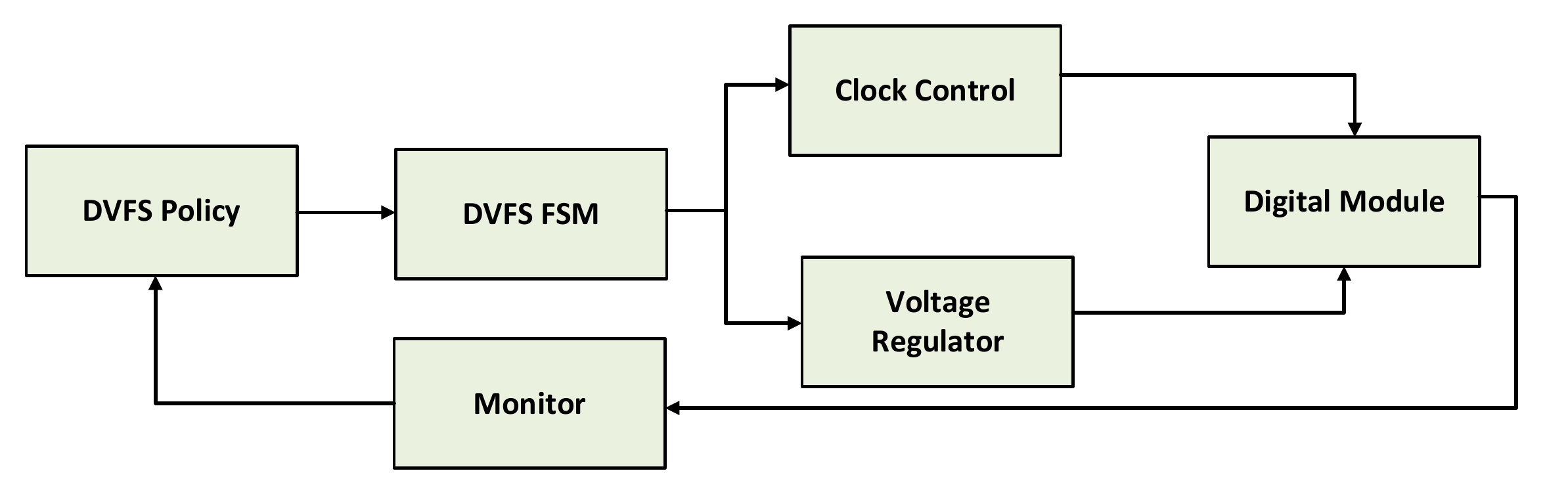}
\caption{\small Block diagram of the proposed DVFS control architecture. The policy selects operating modes based on workload monitoring, while the FSM ensures safe transitions. Clock and voltage control enable operating condition-aware power and thermal management.}
\label{fig:dvfs_ctrl}
\end{figure}

To mitigate operating condition-induced thermal variations in CPO systems, we implement a DVFS controller that adaptively regulates the voltage and frequency of the digital module. As shown in Fig.~\ref{fig:dvfs_ctrl}, the framework includes a policy block, finite state machine (FSM), clock controller, and regulator interface. Three operating modes are supported: \textit{TURBO} (0.95~V, 250~MHz), \textit{NOMINAL} (0.85~V, 150~MHz), and \textit{LOW\_POWER} (0.75~V, 100~MHz). These representative operating points demonstrate runtime thermal adaptation rather than globally optimized DVFS settings.

The controller components are summarized as follows:

\begin{itemize}[leftmargin=*]
\item \textbf{DVFS Policy Block:} Selects the operating mode based on measured switching activity. Since activity directly affects dynamic power (Eq.~\ref{eq:dynamic_power}), the policy regulates both power and temperature.

\item \textbf{DVFS FSM:} Manages safe mode transitions. During performance scaling up, voltage is increased before frequency; during scaling down, frequency is reduced before voltage.

\item \textbf{Clock Control Block:} Adjusts the clock frequency supplied to the digital module.

\item \textbf{Regulator Interface:} Emulates voltage scaling through control signals and timing delays without detailed analog modeling.

\end{itemize}

At runtime, the policy block monitors switching activity over a fixed window and compares it with predefined thresholds. High activity selects \textit{LOW\_POWER} mode to reduce thermal stress, while low activity selects \textit{TURBO} mode to increase throughput. For intermediate activity, the current mode is retained to avoid unnecessary transitions.

\begin{algorithm}[t]
\label{algo:dvfs}
\caption{DVFS Mode Selection Policy}
\begin{algorithmic}[1]
\State $\alpha \gets$ measured workload activity
\If{$\alpha > \alpha_{\text{high}}$}
\State $\text{mode} \gets \text{LOW\_POWER}$
\ElsIf{$\alpha < \alpha_{\text{low}}$}
\State $\text{mode} \gets \text{TURBO}$
\Else
\State $\text{mode} \gets \text{current mode}$
\EndIf
\end{algorithmic}
\end{algorithm}

Algorithm~1 triggers transitions only when threshold conditions persist over a sustained interval, reducing sensitivity to short-term fluctuations. The FSM then applies the corresponding voltage and frequency updates safely. By reducing dynamic power and heat generation, DVFS provides an operating condition-aware control loop for improving the reliability of temperature-sensitive photonic components.

\section{Experimental Setup}\label{sec:setup}

To evaluate the proposed operating condition-aware electro-photonic co-simulation framework, we use a multi-stage toolchain spanning digital, power, thermal, and photonic analysis (Fig.~\ref{fig:sim_method}). \texttt{Synopsys Design Compiler} and \texttt{IC Compiler II} generate post-layout netlists, floorplans, and parasitics using a 32\,nm standard-cell library. Operating condition-driven simulations in \texttt{Synopsys VCS} provide activity data for parasitic-aware power estimation in \texttt{Synopsys PrimeTime}. The resulting power and layout information are then used in \texttt{HotSpot}~\cite{stan2003hotspot} to generate temperature maps, which are transferred to \texttt{Lumerical Interconnect} for thermal-aware photonic analysis.

\subsection{Digital Modules and Simulation Platform}
\label{subsec:digital_modules}

To evaluate the framework across different system scales, we consider three digital designs: an AES module, the Raven SoC, and the Partition A of NVIDIA Deep Learning Accelerator (NVDLA), representing a standalone module, a complete SoC, and a hardware accelerator, respectively. All designs use a 32\,nm standard-cell technology. Post-layout dimensions define the thermal domains. AES and Raven use $1~\mathrm{mm}\times1~\mathrm{mm}$ regions with active areas of approximately $0.453~\mathrm{mm}\times0.451~\mathrm{mm}$ and $0.398~\mathrm{mm}\times0.398~\mathrm{mm}$, while NVDLA uses a $4~\mathrm{mm}\times4~\mathrm{mm}$ domain with a $2.759~\mathrm{mm}\times2.757~\mathrm{mm}$ active area. Spatial power is mapped onto the silicon layer using a $64\times64$ grid. The package stack in Fig.~\ref{fig:cpo_intersection} includes a $1~\mathrm{mm}$ copper heat spreader, a $20~\mu\mathrm{m}$ TIM, and a $60~\mathrm{mm}\times60~\mathrm{mm}\times30~\mathrm{mm}$ heat sink. The spreader is $3~\mathrm{mm}\times3~\mathrm{mm}$ for AES and Raven and $4~\mathrm{mm}\times4~\mathrm{mm}$ for NVDLA. Ambient temperatures are set to $298.15~\mathrm{K}$. For each benchmark, the MRR temperature is extracted from the thermal map and transferred to the photonic simulation to evaluate link reliability.

\vspace{-0.1in}

\subsection{Photonic Simulation Setup and Parameters}

\begin{table}[t]
\caption{Photonic parameters used in \texttt{Lumerical}.}
\label{tab:photonic_params}
\centering
\scriptsize
\setlength{\tabcolsep}{5pt}
\renewcommand{\arraystretch}{0.95}
\begin{tabular}{l c | l c}
\hline
\textbf{Component} & \textbf{Value} &
\textbf{Component} & \textbf{Value} \\
\hline
Laser source  & $5$ dB    & Coupler       & $1$ dB \\
Splitter      & $0.2$ dB  & Waveguide     & $1$ dB/cm \\
Ring drop     & $0.7$ dB  & Ring through  & $0.01$ dB \\
Photodetector & $0.5$ dB  &               &          \\
\hline
\end{tabular}
\vspace{-2mm}
\end{table}

\begin{figure}[!t]
\centering
\includegraphics[width=0.35\textwidth]{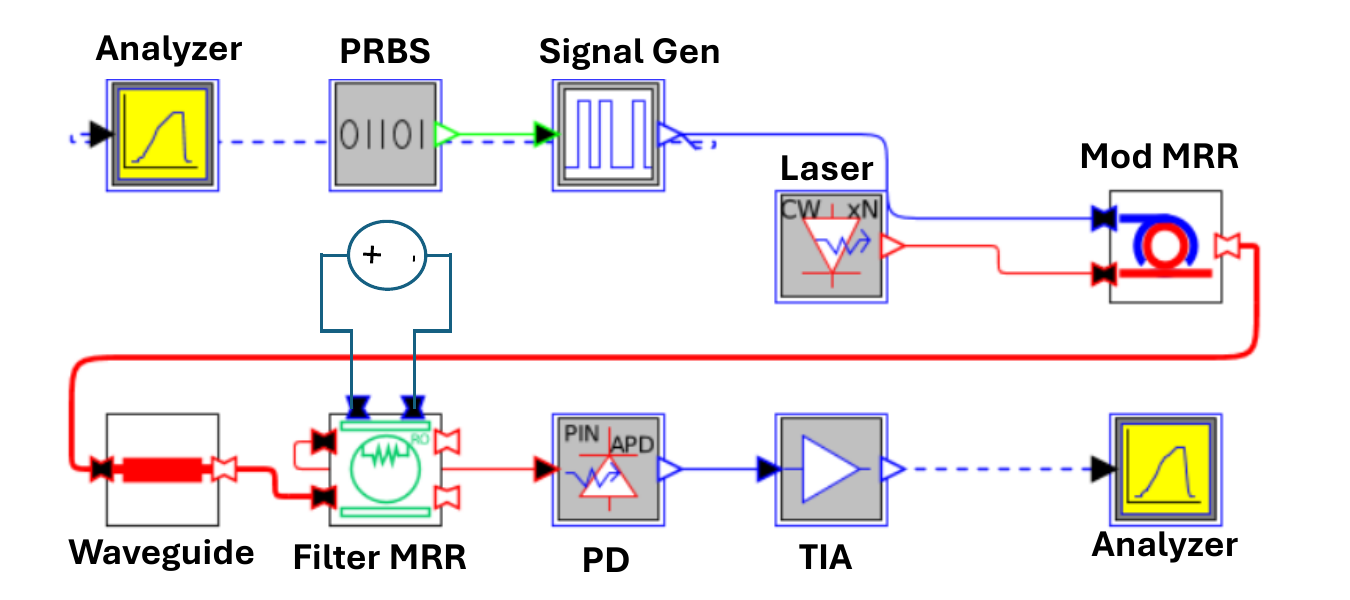}
\caption{\small Photonic interconnect simulation setup in \texttt{Lumerical Interconnect} showing PRBS-driven MRR modulation, waveguide transmission, and receiver-side detection and analysis.}
\label{fig:photonic_setup}
\end{figure}
To evaluate thermal effects on optical transmission, the SiPh interposer link is simulated in Lumerical INTERCONNECT, as shown in Fig.~\ref{fig:photonic_setup}. A pseudo-random bit sequence drives an MRR modulator at 25~Gb/s using a continuous-wave laser. The modulated signal propagates through the waveguide and a second MRR filter, with both MRRs designed for 1550~nm resonance at room temperature. Key device and loss parameters are listed in Table~\ref{tab:photonic_params}. Eye diagrams and BER are evaluated under thermal conditions obtained from the co-simulation framework to quantify temperature-induced signal degradation and link reliability.
\vspace{-0.1in}

\section{Results and Analysis}\label{sec:results}

\begin{figure*}[!t]
\centering
\includegraphics[width=0.9\textwidth]{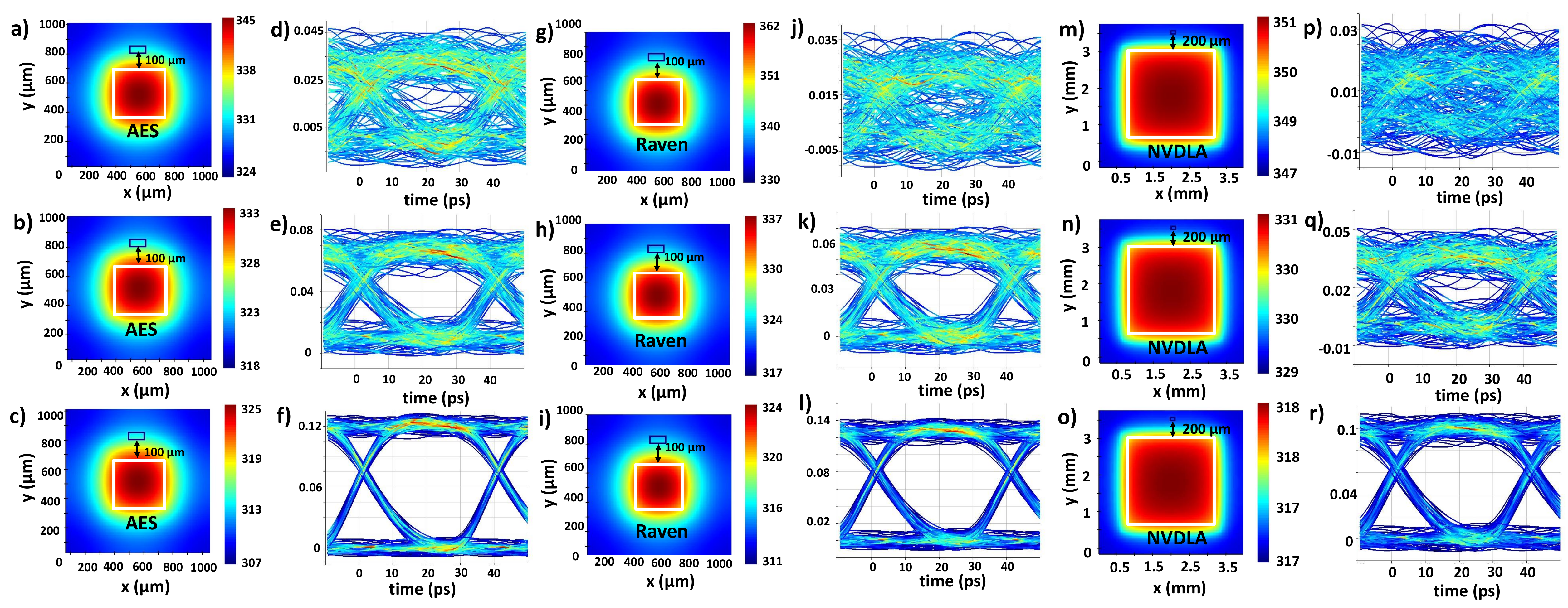}
\caption{\small Thermal maps and corresponding eye diagrams of AES, Raven, and NVDLA designs under different DVFS operating modes. (a)–(c), (g)–(i), and (m)–(o) show the temperature distributions for TURBO, NOMINAL, and LOW\_POWER modes, respectively, while (d)–(f), (j)–(l), and (p)–(r) present the corresponding eye diagrams. The white rectangles denote the digital modules generating operating condition-dependent heat, and the black rectangles indicate the placement of the photonic interconnect. The results illustrate improved thermal profiles and enhanced signal integrity as DVFS reduces temperature across all designs.}
\label{fig:all_results}
\end{figure*}

To systematically evaluate the proposed framework, we organize the results into three parts aligned with the research questions: 

\vspace{-0.1in}

\subsection{Impact of Dynamic Power on Photonic Reliability (Q1)}\label{subsec:rq1}

We first investigate whether operating condition-dependent dynamic power degrades photonic interconnect reliability, as predicted in Sec.~\ref{subsec:math_model}. AES, Raven SoC, and NVDLA are evaluated under varying operating conditions, with conventional heat sinks and heat spreaders included for realistic thermal behavior. The first row in Fig.~\ref{fig:all_results} represents high-workload TURBO operation (0.95~V, 250~MHz), where increased switching activity raises dynamic power and temperature according to Eq.~\ref{eq:dynamic_power}. AES reaches 345~K with a BER of \(1.668 \times 10^{-3}\), Raven SoC reaches 362~K with a BER of \(1.966 \times 10^{-2}\), and NVDLA reaches 351~K with a BER of \(3.515 \times 10^{-2}\). The corresponding eye closure confirms that operating condition-driven thermal hotspots significantly degrade photonic signal integrity and highlights the sensitivity of photonic interconnects to transient temperature variations.

\vspace{-0.1in}

\subsection{Electro-Thermal Framework Evaluation (Q2)}\label{subsec:framework_eval}

Next, we evaluate the proposed framework (Sec.~\ref{subsec:flow}) in capturing operating condition-dependent thermal behavior and its impact on photonic performance. By integrating post-layout parasitics, switching activity (VCD), and thermal modeling, the framework generates spatial temperature distributions across all benchmarks. The heatmaps in Fig.~\ref{fig:all_results} (a–c, g–i, m–o) show hotspots centered around the digital cores (white rectangles), with thermal gradients extending toward the photonic interconnects (black rectangles). Higher switching activity, voltage, and frequency consistently produce higher temperatures, while the resulting thermal maps correlate directly with eye-diagram degradation. This agreement across AES, Raven, and NVDLA confirms that the framework captures the end-to-end relationship between operating conditions, power dissipation, temperature, and photonic performance, highlighting the need for time-resolved switching activity rather than static or averaged power models.


\subsection{DVFS-Based Thermal Mitigation (Q3)}\label{subsec:dvfs_eval}

\begin{table}[t]
\caption{Temperature and BER across DVFS modes for AES, Raven SoC, and NVDLA.}
\label{tab:dvfs_results}
\centering
\scriptsize
\setlength{\tabcolsep}{2.2pt}
\renewcommand{\arraystretch}{0.95}
\begin{tabular}{l|cc|cc|cc}
\hline
\textbf{Mode}
& \multicolumn{2}{c|}{\textbf{AES}}
& \multicolumn{2}{c|}{\textbf{Raven}}
& \multicolumn{2}{c}{\textbf{NVDLA}} \\
\cline{2-7}
& \textbf{T} & \textbf{BER}
& \textbf{T} & \textbf{BER}
& \textbf{T} & \textbf{BER} \\
\hline
\textit{Turbo}
& 345 & $1.67{\times}10^{-3}$
& 362 & $1.97{\times}10^{-2}$
& 351 & $3.52{\times}10^{-2}$ \\
\textit{Nom.}
& 333 & $1.42{\times}10^{-6}$
& 337 & $1.28{\times}10^{-7}$
& 331 & $4.00{\times}10^{-4}$ \\
\textit{Low}
& 325 & $7.57{\times}10^{-25}$
& 324 & $1.21{\times}10^{-20}$
& 318 & $7.31{\times}10^{-22}$ \\
\hline
\end{tabular}
\vspace{-2mm}
\end{table}

Finally, we evaluate the DVFS framework (Sec.~\ref{sec:dvfs}) in mitigating operating condition-induced thermal degradation. Under sustained high activity, the controller transitions from TURBO to NOMINAL and LOW\_POWER modes, progressively reducing voltage, frequency, power, and temperature. For AES, temperature decreases from 345~K to 333~K and 325~K, while BER improves from \(1.668\times10^{-3}\) to \(1.416\times10^{-6}\) and \(7.57\times10^{-25}\), yielding about 21 orders of improvement. Raven SoC drops from 362~K to 337~K and 324~K, with BER improving from \(1.966\times10^{-2}\) to \(1.2776\times10^{-7}\) and \(1.21\times10^{-20}\), corresponding to nearly 18 orders. For NVDLA, temperature decreases from 351~K to 331~K and 318~K, while BER improves from \(3.515\times10^{-2}\) to \(4.002\times10^{-4}\) and \(7.3085\times10^{-22}\), giving about 19 orders of improvement. These results are summarized in Table~\ref{tab:dvfs_results}. Across all benchmarks, DVFS reduces peak temperature by approximately 20--38~K and restores fully open eye diagrams under LOW\_POWER operation. The final BER values are well below the commonly used \(10^{-12}\) error-free optical-link target~\cite{rylyakov201240}. RTL-level simulation further shows a mode-transition latency of approximately \(0.92~\mu\mathrm{s}\), mainly due to the 32-cycle regulator settling time and 4-cycle clock-switching delay. Overall, DVFS provides effective operating condition-aware thermal mitigation by reducing heat generation at the source and limiting thermal hotspots that degrade photonic reliability.

\section{Discussion \& Conclusion}\label{sec:conclusion}

The results provide three key insights. First, operating condition-dependent dynamic power creates thermal hotspots that degrade photonic interconnect reliability, causing eye closure and increased BER under high activity. This validates the thermal behavior in Sec.~\ref{subsec:math_model} and highlights the sensitivity of photonic devices to transient temperature variations. Second, the proposed electro-thermal-photonic framework captures the relationship between operating conditions, power, spatial temperature, and photonic performance across AES, Raven SoC, and NVDLA. Third, DVFS effectively mitigates thermal degradation by scaling voltage and frequency, reducing peak temperature by up to 30--40~K and improving BER by multiple orders of magnitude, reaching up to 21 orders in AES and 19 orders in NVDLA. Unlike static thermal approaches, DVFS reduces heat generation directly at the source.

In conclusion, this work presents an operating condition-aware electro-photonic co-simulation and control framework for improving photonic interconnect reliability in CPO systems. The results demonstrate the importance of incorporating runtime operating conditions into thermal modeling. By combining operating condition-aware thermal analysis with DVFS-based control, the proposed framework provides an adaptive approach for maintaining signal integrity under transient thermal variations in tightly integrated electro-photonic systems.

\newpage

\scriptsize{
\bibliographystyle{IEEEtran}
\bibliography{refs}
}

\end{document}